%% file: task3_overview.tex
\documentclass[conference]{IEEEtran}
\IEEEoverridecommandlockouts
\usepackage{cite}
\usepackage{amsmath,amssymb,amsfonts}
\usepackage{graphicx}
\usepackage{textcomp}
\usepackage[table]{xcolor}
\definecolor{TableHeader}{HTML}{DCE7EF}
\definecolor{TableStripe}{HTML}{F3F6F8}
\definecolor{TableHighlight}{HTML}{E2EFEB}
\usepackage{xspace}
\usepackage{url}
\usepackage{booktabs}
\usepackage{array}
\def\BibTeX{{\rm B\kern-.05em{\sc i\kern-.025em b}\kern-.08em
    T\kern-.1667em\lower.7ex\hbox{E}\kern-.125emX}}

\input{tables/numbers}

\begin{document}
\bstctlcite{task3-bib-control}

\title{Overview of the FinReason Cup 2026 Task 3:\\Financial Audit Verification}

% TODO(authors): affiliations, cities and e-mail/ORCID are placeholders. The
% author list and order follow the citation published on the task site; fill in
% each affiliation before submission.
% Affiliations as published in the Cup's organizing committee listing. The
% author order is the one fixed in the finreason2026task3overview BibTeX entry.
\author{\IEEEauthorblockN{%
Yan Wang\textsuperscript{1,4}, Zhuohan Xie\textsuperscript{2},
Yuechen Jiang\textsuperscript{3}, Lingfei Qian\textsuperscript{1,4},
Xueqing Peng\textsuperscript{4},\\
Yupeng Cao\textsuperscript{1,4}, Yankai Chen\textsuperscript{2},
Preslav Nakov\textsuperscript{2},
Xue Liu\textsuperscript{2}}
\IEEEauthorblockA{%
\textsuperscript{1}\textit{Yale University}, New Haven, CT, USA \quad
\textsuperscript{2}\textit{MBZUAI}, Abu Dhabi, UAE\\
\textsuperscript{3}\textit{University of Manchester}, Manchester, UK\quad
\textsuperscript{4}\textit{The Fin AI}, USA\\
Correspondence: yan.wang.yw937@yale.edu}
}

\maketitle

\begin{abstract}
Task~3 of the FinReason Cup 2026 evaluates financial audit verification:
systems must recover a reported value from a full XBRL filing and compute the
value implied by its relationships, without an explicit data-quality rule
label. We constructed disjoint Development and Test sets of \tthreeNumCases
cases each from \textsc{FinAuditing}, splitting by company, and evaluated
submissions with a frozen LLM judge that distinguishes structural, extraction
and calculation errors. \tthreeNumTeams teams submitted \tthreeNumSubs accepted
Test files; \tthreeTopTeams finished joint first at \tthreeTopAcc\% accuracy.
All teams scored lower on \texttt{DQC\_US\_0015}, whose correction is a sign
flip once the rule is known, than on \texttt{DQC\_US\_0126}, by
\tthreeGapMin--\tthreeGapMax percentage points. A direct audit found no
extraction mismatch attributable to a power-of-ten rescaling or sign reversal.
Across teams, \texttt{DQC\_US\_0117} carried the score spread, making the
benchmark's effective size far smaller than its nominal size. Deterministic
re-scoring changed accuracy by at most \tthreeScorerDeltaMax points but reversed
the listing order of \tthreeScorerTieFlipped of \tthreeScorerTiePairs
equal-accuracy pairs, supporting joint placings. All \tthreeDevComparable
comparable teams scored below their Development best; the drop is an upper
bound on the generalization gap because Development selects the best attempt
and Test the last valid submission. Working Notes describe
\tthreeSysReported systems, of which \tthreeSysNoModel use no language model
at prediction time; this describes submitted approaches, not a controlled
comparison of methods. We also document the repair of truncated inputs and a
case-id defect that exposed rule labels. Negation patterns cannot distinguish
exploitation of that defect from correct rule identification. The findings
motivate broader discriminating rule coverage and clean cases alongside
flagged inconsistencies.
\end{abstract}

\begin{IEEEkeywords}
financial reporting, XBRL, audit verification, data quality, large language
models, shared task, benchmark
\end{IEEEkeywords}

\section{Introduction}

A tagged financial figure is not necessarily a consistent one. In XBRL
filings, checking a reported value requires locating the fact and tracing the
relationships that constrain it. Those relationships span the instance
document, schema, linkbases and US GAAP taxonomy: the structure that enables
automated verification also distributes its evidence across multiple sources.
Task~3 asks systems to recover that evidence and return both the reported value
and the value implied by the filing.

Producing the structured filing is itself a learning problem, studied as
financial numeric entity recognition~\cite{loukas-etal-2022-finer}, extreme
numeral labelling~\cite{khatuya-etal-2024-parameter}, and whole-filing
extraction and structuring~\cite{wang2026fintagging}.
This requirement extends beyond the United States: the European Single
Electronic Format mandates inline XBRL for annual financial reports across
the EU~\cite{esma2025manual}. Task~3 checks whether the resulting tagged
figures are internally consistent.

The XBRL US Data Quality Committee (DQC) publishes consistency
rules~\cite{xbrlus-dqc-rules} that underpin Task~3 of the FinReason Cup
2026~\cite{finreason2026overview}. The three tasks address complementary
financial reasoning problems: calculations from supplied facts in
Task~1~\cite{finreason2026task1overview}, hedge choices before returns are known
in Task~2~\cite{finreason2026task2overview}, and verification of reported figures
against accounting rules in Task~3. Given a question about one filing element,
the whole filing and the US GAAP taxonomy, Task~3 systems return the reported
value and the value implied by the filing's relationships. The applicable DQC
rule is withheld so that systems must identify the check;
Section~\ref{sec:withheld} explains the shortcut that revealing it would permit.

This overview documents the task, submitted systems and evaluation outcomes:

\begin{itemize}
\item A task formulation and two hidden evaluation sets of \tthreeNumCases cases
each, split at the level of the filing company so that no company's statements
appear on both sides, with a fixed rule quota that suppresses a shortcut
inherent in one of the three rules (Section~\ref{sec:data}).
\item An evaluation protocol using a short-circuiting four-way rubric scored by a
frozen judge configuration, over a three-phase submission platform whose Test
phase returns a receipt and no score (Section~\ref{sec:eval}).
\item The final results for all \tthreeNumTeams teams, with accuracy broken down by
DQC rule, and an account of the documented systems
(Sections~\ref{sec:results} and~\ref{sec:systems}).
\item A submission-level error analysis separating extraction mismatches from
calculation errors, and identifying \texttt{DQC\_US\_0117} as the main source
of score variation (Section~\ref{sec:analysis}).
\item A disclosure of the case-id ordering defect and the repair of truncated
inputs, with explicit limits on what can be inferred about their effects
(Section~\ref{sec:integrity}).
\end{itemize}

\section{Related work}
\label{sec:related}

\textbf{Financial evidence extraction and reasoning.} FinQA studies
numerical reasoning over earnings reports~\cite{chen-etal-2021-finqa},
TAT-QA combines tables and text~\cite{zhu-etal-2021-tat}, and MultiHiertt
adds hierarchical tables~\cite{zhao2022multihiertt}. DocFinQA makes retrieval
part of whole-document reasoning~\cite{reddy2024docfinqa}.
FinCriticalED examines the preceding visual extraction step, evaluating OCR
at the level of financial facts~\cite{he2025fincriticaled}.
Task~3 instead supplies structured source documents and their taxonomy,
with a median of \tthreeMedianPromptChars characters per case.

\textbf{Structured reporting and audit verification.}
FinTagging produces structured filings~\cite{wang2026fintagging}, while
FinReporting maps cross-jurisdiction disclosures into a unified
ontology~\cite{zhang-etal-2026-finreporting}.
AuditWen adapts instruction tuning to audit tasks~\cite{huang2024auditwen};
RKEFino1 incorporates financial regulatory knowledge~\cite{wang2025rkefino1}.
The Regulations Challenge likewise evaluates knowledge of financial
standards, including XBRL~\cite{wang-etal-2025-finnlp}.
Numerical consistency verification has a narrower target:
\textsc{FinAuditing} established the taxonomy-structured, multi-document
problem and supplied our source filings~\cite{wang2026finauditing}.
AUDITFLOW develops an executable symbolic environment for structured
reporting verification~\cite{wang2026auditflow}.
Task~3 contributes a shared-task evaluation with withheld rule labels and
paired reported and expected values.

\textbf{Financial model evaluation.} PIXIU, FinBen and the Open FinLLM
Leaderboard evaluate broad financial capabilities~\cite{NEURIPS2023_6a386d70,NEURIPS2024_adb1d9fa,lin2025openfinllm}.
MultiFinBen covers multiple languages and modalities~\cite{peng-etal-2026-multifinben},
while Plutus addresses low-resource settings~\cite{peng-etal-2025-plutus}
and Ebisu focuses on Japanese finance~\cite{peng2026ebisu}.
UCFE evaluates user-oriented expertise~\cite{yang-etal-2025-ucfe},
Fino1 examines reasoning transfer~\cite{qian2025fino1}, and FinDendro measures
temporal knowledge and self-reports for financial backtesting~\cite{qian2026findendro}.
Task~3 evaluates consistency within supplied filings.

\textbf{Financial agents and evaluation targets.}
FinCon and InvestorBench study financial decision-making~\cite{NEURIPS2024_f7ae4fe9,li-etal-2025-investorbench};
EnterpriseArena studies long-horizon enterprise resource allocation~\cite{han2026cfo},
and When Agents Trade evaluates live multi-market trading~\cite{qian2026agentstrade}.
FinCosmos combines user interaction, Web data acquisition and programmatic
verification of backtest outputs~\cite{cao2026fincosmos}.
FinTrace evaluates tool-calling trajectories~\cite{cao2026fintrace},
while Herculean covers broader agentic financial intelligence~\cite{peng2026herculeanagenticbenchmarkfinancial}.
Task~3 instead scores final numeric pairs without execution traces.
Within the FinReason Cup~\cite{finreason2026overview}, it complements
FinChain-based reasoning~\cite{xie-etal-2026-finchain,finreason2026task1overview}
and market-neutral hedging~\cite{finreason2026task2overview}.
Expected values follow the filing's arithmetic, motivating zero-tolerance scoring.

\section{Task definition}
\label{sec:task}

\subsection{Inputs and outputs}

One case is one question about one numeric fact in one filing. The prompt a
participant receives contains the question and the filing in full: the schema
document, the presentation, calculation, definition and label linkbases, the
instance document, and the US GAAP taxonomy. Nothing is pre-extracted and no
relationship is pre-computed. In the Test set the median prompt is
\tthreeMedianPromptChars characters and the largest is \tthreeMaxPromptChars
(Table~\ref{tab:data}), making evidence retrieval a substantial part of the task.

The required output is a JSON object with exactly two keys:

\begin{quote}
\texttt{\{"extracted\_value": \textit{v}, "calculated\_value": \textit{v}'\}}
\end{quote}

\noindent where \textit{v} is the value as actually reported in the instance
document and \textit{v}' is the value implied by the filing's calculation
relationships. Both are reported as numeric strings; the pair is what makes the
task auditable, because a system that merely detects that something is wrong
cannot produce \textit{v}', and a system that extracts well but reasons badly
produces a correct \textit{v} with an incorrect \textit{v}'.

\subsection{The three rules}

Cases are drawn from three DQC rules~\cite{xbrlus-dqc-rules}:

\begin{itemize}
\item \texttt{DQC\_US\_0015} (\emph{Negative Values}) concerns elements reported with
a sign the taxonomy does not admit. In this collection the expected
\texttt{calculated\_value} is the negation of the \texttt{extracted\_value} in
100\% of these cases.
\item \texttt{DQC\_US\_0117} (\emph{Financial Statement Tables Dimensional
Cross Check}) checks whether values reported along a dimension agree with the
reported total of those values.
\item \texttt{DQC\_US\_0126} (\emph{FS Calculation Check with Non Dimensional
Data}) checks whether non-dimensional facts in the statements satisfy the
calculation relationships declared for them.
\end{itemize}

\subsection{Why the rule label is withheld}
\label{sec:withheld}

A participant input carries only an \texttt{id} and the \texttt{query}. The rule
label is withheld because it can reveal the required operation. For
\texttt{DQC\_US\_0015} the label is very nearly the answer: a system that knows
a case is a \texttt{DQC\_US\_0015} case needs only to extract the reported value
and negate it, with no reasoning over the linkbases at all. Revealing the label
would therefore convert 162 of the \tthreeNumCases cases into an extraction
exercise. The same shortcut does not exist for the other two rules, where the
expected value has to be computed from the declared relationships: in the Test
set the expected value is the negation of the reported one in 50 of the 464
\texttt{DQC\_US\_0126} cases (\tthreeSigGoldNegTwentySix\%) and in none of the
\texttt{DQC\_US\_0117}
cases.

This asymmetry drives two design decisions: the rule quota in
Section~\ref{sec:data}, and the seriousness with which we treat the ordering
defect in Section~\ref{sec:integrity}.

\section{Data}
\label{sec:data}

\input{tables/dataset}

\subsection{Construction}

The hidden sets are built from \textsc{FinAuditing} source
filings~\cite{wang2026finauditing}, each case retaining its filing's CIK (the
SEC's company identifier) and its row in the source collection, so that every
published case is traceable to its origin.

\textbf{Splitting by company, not by case.} A single filing yields up to 72
cases. Sampling cases independently would therefore place the same company's
schema, linkbases and instance document on both sides of the split, and a system
that had seen one of a company's elements in Development would meet the rest of
that company's statements again in Test. We assign whole companies instead:
\tthreeNumCases cases per side drawn from 455 companies in total, 228 on the
Development side and 227 on the Test side, with no company on both.

\textbf{A fixed rule quota.} A quota of 162/54/464 is applied to both sides, so the two
hidden sets are identically composed and the scores use the same rule weights.
Selection of submissions still limits
comparability (Section~\ref{sec:devtest}). The quota is also what suppresses the
\texttt{DQC\_US\_0015} shortcut: because that rule is capped at 162 of
\tthreeNumCases cases, a system that solves only the sign-flip rule cannot place
well. The sampling uses a fixed seed (20260923) and the assignment is recorded
in a manifest, so the sets are reproducible.

\subsection{What the sets do and do not contain}

Three sets were released in total (Table~\ref{tab:data}). The Practice set is
the public FinMR sample shipped with the starter kit: 332 cases with their
labels, for debugging a pipeline end to end. The Development and Test sets are
organizer-built, released as inputs only, with the gold held privately
throughout.

\textbf{Every case has different reported and expected values.} The task
therefore measures recovery and correction of a flagged inconsistency; it does
not test whether a system can identify an already consistent filing. With no
clean cases, false-positive rates cannot be measured
(Section~\ref{sec:limits}).

\section{Evaluation}
\label{sec:eval}

\subsection{The rubric}

A prediction is assigned exactly one of four labels, checked in order and
short-circuiting at the first failure:

\begin{itemize}
\item \textbf{S} (structural): the output is not the required two-key JSON
object.
\item \textbf{E} (extraction): the structure is valid but
\texttt{extracted\_value} does not equal the gold value in numeric meaning
(``\texttt{-1,284}'' and ``\texttt{-1284}'' are equal).
\item \textbf{C} (calculation): the extraction is right but
\texttt{calculated\_value} does not match exactly, with zero tolerance.
\item \textbf{A} (accurate): all three checks pass.
\end{itemize}

We report the four as rates over the whole set: ACC, SER, EER and CER. Because
the rubric short-circuits, each case contributes to exactly one of them and the
four sum to 100. The categories separate output construction, extraction and
calculation failures that aggregate accuracy would conceal.

\subsection{The judge}

Labels are assigned by an LLM judge under a configuration frozen before the
Development phase opened: \texttt{openai/gpt-5-mini} with minimal reasoning
effort, prompt version \texttt{finmr-judge-v1} (taken verbatim from the
\textsc{FinAuditing} reference implementation), evaluation version 1.1. The
judge sees only the gold answer and the prediction, never the filing, so its
task is numeric-equality checking under formatting variation rather than
financial reasoning. An incomplete submission is rejected at validation and not
scored at all, rather than being scored with its missing cases counted as
structural errors.

The official results in this paper were produced by one run of that
configuration over all \tthreeNumTeams graded submissions against a single gold
file, whose SHA-256 begins \texttt{\tthreeGoldHash} and is published with the
results~\cite{finreason2026task3results}. Every submission parsed; no team lost
a case to file format.

\subsection{How much does the judge decide?}
\label{sec:judgecheck}

To measure sensitivity to the scorer, every one of the \tthreeNumScored graded submissions was scored a second time
by a deterministic reference matcher, which compares the two fields after
normalising thousands separators and sign notation and accepts nothing else.

Accuracy differences are small and one-directional. Official
accuracy exceeds deterministic accuracy by between \tthreeScorerDeltaMin and
\tthreeScorerDeltaMax points, a median of \tthreeScorerDeltaMedian;
\tthreeScorerIdentical submissions score identically under both, and
\tthreeScorerBelow score lower under the judge. These aggregate differences
bound score sensitivity to the choice of scorer;
they do not establish which scorer is correct on each disagreement.

Listing positions are more sensitive because the leading scores are close. \tthreeScorerMoved of the \tthreeNumTeams teams
occupy a different position under the matcher, and of the
\tthreeScorerTiePairs pairs that share an accuracy under the judge,
\tthreeScorerTieFlipped are ordered the other way round by the matcher. The
leading pair is the clearest case: under the deterministic matcher
\tthreeTopTeams are identical on \emph{every} metric: accuracy
\tthreeLeadDetAcc\%, calculation error \tthreeLeadDetCer\%, extraction error
\tthreeLeadDetEer\%. No error-rate tiebreak separates them, so their listing
order is determined by team name.

Neither scorer is ground truth; the matcher is simply stricter about
formatting. The instruments broadly agree on accuracy but can disagree on the listing
order within tied groups.
Section~\ref{sec:results} draws the consequence.

\subsection{Three phases}

The platform ran three phases with deliberately different feedback:

\begin{itemize}
\item \textbf{Practice}: the 332 public cases, scored instantly against the
labels the participant already has, never ranked. Rate-limited per address
rather than per team, because there is nothing to protect.
\item \textbf{Development}: organizer gold, a public leaderboard, three
submissions per team per day in the stated policy, enforced per account
(Section~\ref{sec:integrity}). The quota exists because the phase returns a
score: unlimited scored attempts against a hidden set is a search procedure, not
an evaluation.
\item \textbf{Test}: organizer gold, unlimited submissions, and \emph{no
score returned at all}; a submission receives an acceptance receipt. The
\tthreeNumTeams final scores were computed once, after the deadline
(\tthreeDeadlineAoE).
\end{itemize}

\textbf{The last valid submission counts, not the best one.} Because the Test
phase returns no score, a team cannot use the held-out cases to choose among its
own candidate files; choosing is part of the task. Taking the best of several
Test submissions would have handed that choice to the organizers and quietly
removed it from the task. Each valid submission supersedes the last, and
earlier records are retained
privately for audit.

\subsection{Baselines}

Four deliberately simple organizer baselines, also without rule labels,
illustrate the scoring behavior; all four are published with the
results~\cite{finreason2026task3results}. ``Do nothing'' answers 0 everywhere.
``Extraction only'' reads the reported figure and then asserts that the filing
agrees with itself, which no case in these sets does, so it scores no accurate
answers at all and turns every correct extraction into a calculation error.
``Sign flip'' negates whatever it extracted, the \texttt{DQC\_US\_0015}
shortcut applied blindly, and reaches \tthreeBaselineSignDevAcc\% on
Development. The ``Rule-based'' baseline computes the weighted
sum of an element's calculation children, falling back to the balance declared
in the taxonomy, for \tthreeBaselineRuleDevDet\% on Development under the
deterministic matcher and \tthreeBaselineRuleAcc\% under the official judge.
These are diagnostic references, not competitive systems, and their
Development scores do not measure a matched Test improvement.

\section{Participation}
\label{sec:participation}

\tthreeNumTeams independent teams completed the Test phase, submitting \tthreeNumSubs
accepted files between them; \tthreeNumLate arrived after the deadline. The same
teams made \tthreeDevTotalSubs Development submissions. Test uploads per team range from 1 to
10, with a median of 3. We scored \tthreeNumScored submissions, taking the latest
valid file from each team.

Two of the \tthreeNumTeams entries are merged rows: one system that submitted from
more than one registered account, ranked once. Section~\ref{sec:integrity}
documents both cases and the reasoning behind merging rather than
disqualifying.

\section{Results}
\label{sec:results}

\input{tables/results}

Table~\ref{tab:results} gives the final ranking with accuracy by DQC rule.

The field is compressed at the top. \tthreeTeamsAboveNinetyFive of \tthreeNumTeams teams reach
at least 95\% accuracy, the median is \tthreeAccMedian\% and the weakest ranked
entry is \tthreeAccMin\%. \tthreeJointGroups pairs of teams share an accuracy to the
second decimal.

\textbf{Joint placings.} Teams that answered the same number of cases correctly
finished level, and the board reports them as joint at that rank. The leading
case makes the reason concrete: \tthreeTopTeams each answered \tthreeTopCorrect of
\tthreeNumCases cases correctly, and are wrong on the same number of cases under
every one of the three rules; the two entries differ only in how their 15
incorrect cases divide between extraction and calculation error: 3 and 12
against 2 and 13. A total order on the board still requires a tiebreak, and we
use the ordering the Development leaderboard applied throughout the Cup (ACC,
then CER, EER, SER, then team name). But that tiebreak separates the leading
pair on the attribution of a single case, which is not a difference in what the
two systems achieved, and reporting it as a first and a second place would
assert a result the measurement does not support.
Section~\ref{sec:judgecheck} makes the point concrete: re-score the same two
files with a deterministic matcher instead of the judge and they become
identical on every metric, while \tthreeScorerTieFlipped of the
\tthreeScorerTiePairs tied pairs change places. An order that depends on which
scorer is used is a property of the instrument, not of the systems. The same treatment applies to
all \tthreeJointGroups tied pairs.

\section{Participating systems}
\label{sec:systems}

\subsection{What the submissions already show}
\label{sec:signatures}

Each submission contains \tthreeNumCases numeric pairs whose numerical
patterns can be examined independently of the system description. All
\tthreeSigComplete submissions contain both fields in parseable form for
every case, so schema compliance does not distinguish the systems. Table~\ref{tab:signatures} reports negation and
identity-answer rates alongside rule accuracy, with a gold row that separates
an operation the task requires from one that conflicts with the answers.

\input{tables/signatures}

Applying the required operation does not ensure a correct answer.
\tthreeSigFullNegation of the \tthreeNumTeams teams answer all 162
\texttt{DQC\_US\_0015} cases with the negation of their own extracted value,
which is the operation that rule calls for in 100\% of these cases. Their
accuracy on the rule is nonetheless between \tthreeSigFullNegAccMin\% and
\tthreeSigFullNegAccMax\%. For those teams, every case lost on the rule was lost
despite applying the required negation to an incorrect extracted value. This is the
per-team form of the measurement in Section~\ref{sec:taxonomy}.

Negation on the dimensional cross-check is inconsistent with the gold answers,
which never negate a \texttt{DQC\_US\_0117} case: that rule compares a reported
total against the sum of its dimensional members. \tthreeSigOffRuleTeams teams
negate on multiple cases, up to \tthreeSigOffRuleMaxCases of the 54
(\tthreeSigOffRuleMax\%). This is consistent with applying the wrong rule,
but the pairs alone do not establish how the operation was selected.

On \texttt{DQC\_US\_0126} the negation rate runs
\tthreeSigNegTwentySixMin--\tthreeSigNegTwentySixMax\% across all
\tthreeNumTeams teams, against a gold rate of \tthreeSigGoldNegTwentySix\%:
close to the baseline, and so not by itself a sign of indiscriminate flipping.

Identity answers, which return the extracted value unchanged and so assert that
no correction is needed, are rare. \tthreeSigIdentZero of the \tthreeNumTeams
teams never produce one and the highest rate is \tthreeSigIdentMax\% of all
cases; Section~\ref{sec:taxonomy} measures what they cost.

\subsection{The teams' own accounts}

\input{tables/systems}

\input{tables/systems-coverage}

The documented systems predominantly use rule execution at prediction time:
\tthreeSysNoModel of the \tthreeSysReported produce answers without a
language model, and Ting-Yi, the documented exception, placed at rank
\tthreeSysModelRank. The distinction is about answer generation, and
abbo~\cite{wnsc03227} draws it directly: model assistants wrote its Task~3
solver, and no model is called when the solver runs. Their ranks do not
establish a causal advantage for either approach, and the coverage statement
above limits the observation to teams that submitted notes.

\textbf{Rule implementation.} The systems in Table~\ref{tab:systems} fall
into two broad implementation families. Most teams rebuild the rules from the
published XULE source, closely enough that EDB~\cite{wnsc03222} reproduces
duplicate-fact handling, unit alignment and rounding tolerance, while
xai~\cite{wnsc03221} and HumanSlop~\cite{wnsc03232} work from that source
directly. The rest reconstruct the check from the filing's own structure:
TieOut~\cite{wnsc03226} rebuilds role-specific calculation graphs,
KevinSoLab~\cite{wnsc03211} audits the calculation linkbase in several passes
with exact rational arithmetic, and sader~\cite{wnsc03219} builds candidates
without implementing the full applicability logic. These accounts differ in rule coverage and candidate selection even among
systems that use no model at prediction time.

\textbf{Rule execution and answer selection.} Running every check on every
case, as EDB does, avoids requiring the rule label
(Section~\ref{sec:withheld}) but can produce multiple candidate answers.
The notes describe separate selection policies: EDB orders candidates by a fixed evidence priority,
FinProbeBench~\cite{wnsc03229} settles ambiguous ones with a policy chosen on
Development, and DOVE~\cite{wnsc03230} audits the choice, reporting that
reordering the facts of a case changes some of its Test predictions.
besk.tech~\cite{wnsc03212} runs Arelle and XULE live, but as a diagnostic
comparison on selected cases rather than as its prediction pipeline.
% SOURCE: SC03222, methodology; SC03212, Sections III and IV-A;
% SC03221, Sections VI-VII. These are participant reports, not organizer audits.
% SOURCE CORRECTION: with author authorization, data/systems.json now records
% bespoke implementations for besk.tech (SC03212 III, IV-A) and NTaiwanUs
% (SC03210 IV-B). Table V was regenerated from the corrected source records.
% Diagnostic engine runs are not classified as the prediction architecture.

\textbf{A model-assisted alternative.} lucaluo925~\cite{wnsc03201} routed
uncertain cases to a language model given structured evidence from its engine.
On the selected Practice subset the hybrid answered fewer cases correctly than
the engine alone, and the team did not carry it into Development. This negative result is specific to that routing experiment
and does not establish a general advantage for either approach.
% SOURCE: SC03201, Section V-D (H13), evaluated on non-degenerate Practice cases.
% NEEDS MACRO: the reported hybrid loss of three correct Practice cases.

\section{Analysis}
\label{sec:analysis}

\begin{figure}[t]
\centering
\includegraphics[width=\columnwidth]{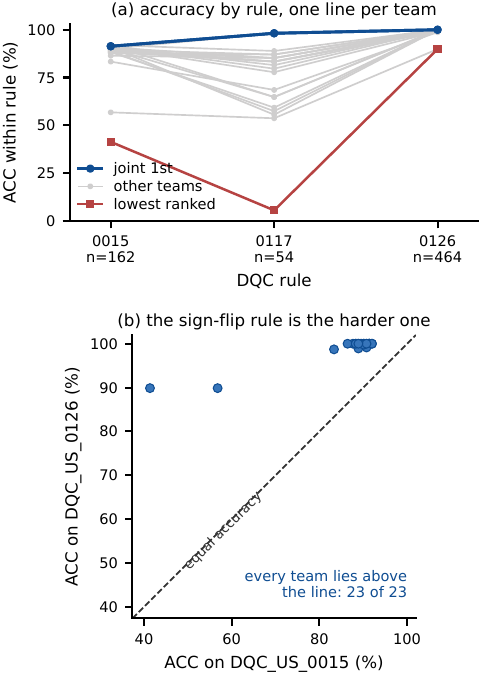}
\caption{Test accuracy by DQC rule for the \tthreeNumTeams ranked teams, using
the official scoring run in Table~\ref{tab:results}. (a) Each line represents
one team; \texttt{DQC\_US\_0117} has the widest accuracy range, while
\texttt{DQC\_US\_0126} is nearly saturated. (b) Each point represents one
team's accuracy on \texttt{DQC\_US\_0015} (horizontal axis) and
\texttt{DQC\_US\_0126} (vertical axis). All points lie above equal accuracy:
the sign-flip rule scores lower for every team.}
\label{fig:perrule}
\end{figure}

\subsection{A simple correction does not make an easy case}

The rule with the simplest correction was not the easiest to solve
(Fig.~\ref{fig:perrule}). Once identified, \texttt{DQC\_US\_0015} requires
only negating the reported value. Yet all \tthreeNumTeams teams score lower on
it than on \texttt{DQC\_US\_0126}, by \tthreeGapMin--\tthreeGapMax percentage
points. For teams that consistently apply the negation, the remaining failures
occur despite choosing the expected operation
(Section~\ref{sec:signatures}). This comparison establishes that correction
complexity alone does not explain difficulty; it does not isolate rule
identification from extraction or computation.

The official rubric locates most errors after output construction. Averaged
across teams, structural error is \tthreeMeanSER\%, extraction error
\tthreeMeanEER\% and calculation error \tthreeMeanCER\%; the largest
structural error rate is \tthreeMaxSER\%. Structural compliance is not a test
of rule identification. To examine the numerical failures directly, we next
compare submitted values with the gold pairs independently of the judge.

\subsection{What the wrong answers were wrong about}
\label{sec:taxonomy}

The direct audit covers every field of every graded Test submission:
\tthreeErrJudgements case judgements, \tthreeErrAccuratePct\% of them
correct on both fields. These direct comparisons need not reproduce the
official judge's category counts.

Extraction mismatches do not follow a simple scale or sign transformation. Of
the \tthreeErrExtWrong extraction
mismatches, \tthreeErrExtScale are the gold value at a different power of ten and
\tthreeErrExtSign are the gold value with the wrong sign. \tthreeErrExtZeroPct\%
are the literal \texttt{0} that the input format documents as ``not found''; the
rest are other numeric mismatches, and only \tthreeErrExtWithinTwo of them
are even within a factor of two of the gold. Neither tested transformation
explains these mismatches; the values alone do
not identify which source fact, if any, a system selected. The mismatches are
also concentrated by rule:
\tthreeErrExtOnFifteen fall on \texttt{DQC\_US\_0015} and
\tthreeErrExtOnTwentySix on \texttt{DQC\_US\_0126}. Thus, the direct audit
finds no extraction mismatch on
\texttt{DQC\_US\_0126}; its residual numerical errors are calculation errors.

Identity answers account for \tthreeErrCalNoErrorPct\% of the
\tthreeErrCalWrong calculation errors (\tthreeErrCalNoError cases). They
return the extracted value unchanged as the calculated value, asserting that
the filing agrees with itself. Every case in these sets was drawn from a rule the filing
already fails (Section~\ref{sec:withheld}), so that answer is wrong by
construction. The behaviour is confined to \tthreeErrCalNoErrorTeams of the
\tthreeNumTeams teams, \tthreeErrCalNoErrorTopTwo of the
\tthreeErrCalNoError cases coming from the two lowest-ranked entries alone.
This behavior is consistent with a ``no discrepancy'' fallback, but the
submissions do not reveal its cause. It also illustrates the limitation in
Section~\ref{sec:limits}: a set containing only flagged inconsistencies cannot
distinguish reliable discrepancy detection from always claiming a discrepancy.

\subsection{What actually separates the field}

\texttt{DQC\_US\_0126} is 464 of \tthreeNumCases cases and is nearly saturated: its
median accuracy across teams is \tthreeRuleTwentySixMedian\% and its mean is
\tthreeRuleTwentySixMean\%. It therefore
contributes almost nothing to the spread, despite being the majority of the set.

\texttt{DQC\_US\_0117} is the discriminating rule, and it is where
Fig.~\ref{fig:perrule}(a) fans out. It is only 54 cases, but
accuracy on it ranges from \tthreeRuleMaxAcc\% down to \tthreeRuleMinAcc\%,
a wide range on the smallest rule subset. The
dimensional cross-check requires a system to find all the members reported along
a dimension and sum them, which is the one sub-problem in this task where the
relevant facts are scattered rather than declared in a single calculation arc.
A benchmark whose spread is carried by this small subset has an effective
size far smaller than its nominal \tthreeNumCases cases, and differences of a few tenths
of a point between mid-table teams should not be read as meaningful.

\subsection{Test scores fell below Development bests}
\label{sec:devtest}

The two hidden sets are disjoint in their filing companies but identical in
size and rule composition, allowing a descriptive comparison of scores with the same rule weights.
Table~\ref{tab:results} gives
both for the \tthreeDevComparable teams whose Development figures rest on the
same scoring basis as their Test score; \tthreeDevExcluded are excluded,
four because the judge service failed on at least one of their Development runs
and the recorded best therefore falls back to the deterministic scorer, and one
because no Development submission was made under that team name.

Of those \tthreeDevComparable teams, \tthreeDevImproved scored higher on Test
than on Development. The decline was a median of
\tthreeDevDropMedian points and by between \tthreeDevDropMin and
\tthreeDevDropMax. Two teams, \tthreeDevPerfectTeams, reached 100.00\% on
Development; they finished Test at \tthreeDevPerfectTest\% respectively.

The comparison combines selection effects with any generalization gap. A
Development best is the maximum over all of a team's attempts, while the Test
figure comes from the last valid submission, rather than the best, as specified
in Section~\ref{sec:eval}. The gap may therefore reflect selection rather
than generalization, and the drop should be read as an upper bound on the
distribution shift between two company samples rather than as an estimate of
it. We also compared Development submission counts with the drop from Development
best to Test accuracy. The correlation is
\tthreeDevCorr over the \tthreeDevComparable teams and \tthreeDevCorrTrimmed with
the weakest team removed; at this sample size that supports no claim in either direction, and we
report it only so that the submission counts in Table~\ref{tab:results} are not read as
evidence of one.

To reduce this ambiguity, the next edition could ask each team to
name, at Test submission time, which of its Development submissions came from
the same pipeline. The two scores would then be comparable system by system,
reducing the mismatch between selecting a Development best and a final Test
submission.

\subsection{Long context as a possible source of difficulty}

With a median Test prompt of \tthreeMedianPromptChars characters and a maximum
of \tthreeMaxPromptChars, the inputs require systems to locate evidence across
large structured documents. The Working Notes (Section~\ref{sec:systems})
show that this often involves parsing and selecting facts for rule execution,
rather than fitting the full filing into a model's context window. The scores
do not directly separate parsing, retrieval, candidate selection and reasoning
failures. Long inputs are therefore a plausible source of difficulty, not an
identified cause of the observed errors.

\section{Data integrity}
\label{sec:integrity}

\subsection{A case-id ordering defect}

\textbf{What the defect was.} The released files assigned case ids over the
rule-sorted sample rather than over a shuffle. The ids therefore formed three
contiguous blocks whose boundaries were exactly the quota: ids
\texttt{TEST3\_000000}--\texttt{000161} are the 162 \texttt{DQC\_US\_0015}
cases, \texttt{000162}--\texttt{000215} the 54 \texttt{DQC\_US\_0117} cases, and
\texttt{000216}--\texttt{000679} the 464 \texttt{DQC\_US\_0126} cases. The
Development set is identical in structure under the \texttt{DEV3\_} prefix. A
case id alone thus identified its rule, and withholding the label from the input
records did not conceal it. For \texttt{DQC\_US\_0015}, this exposed the
required correction operation (Section~\ref{sec:withheld}).

\textbf{How it was found.} A participant reported the ordering privately to the
organizers on 22 October 2026, three days before the Test deadline, rather than
using it. They are thanked in the acknowledgements at their request.

\textbf{What we did.} The set builder now assigns ids after a seeded shuffle, so
an id carries no information about the rule. The previous grouped assignment is
retained behind an explicit flag that reproduces the released 2026 files byte
for byte, so those files remain auditable.

We deliberately did \emph{not} reassign case ids or re-release the sets to
repair this ordering defect. This decision was separate from the content
repair described below. The report arrived three days before the deadline; replacing the inputs at that
point would have invalidated every run already completed. The defect was also
symmetric: identical for all teams, present from the first day of the
Development phase, and equally visible to anyone who looked at the id ranges.
Withdrawing the affected rule was likewise rejected, since
\texttt{DQC\_US\_0015} is 162 of \tthreeNumCases cases and the quota exists
precisely to balance the three rules.

\textbf{What the submissions establish.} The observed patterns do not provide
evidence that a team exploited the ordering. All teams still score lower on
\texttt{DQC\_US\_0015} than on \texttt{DQC\_US\_0126}
(Section~\ref{sec:analysis}). Within the exposed block, structural error is at
most \tthreeBlockSERMax\% and is zero for \tthreeBlockSERZero teams; extraction
and calculation error rates span \tthreeBlockEERRange\% and
\tthreeBlockCERRange\%, respectively. These measurements describe residual
errors, not the counterfactual scores without the defect.

\tthreeSigFullNegation teams negate their extracted value throughout the
block. Correct identification from the filing produces exactly the same
pattern, so the negation rate cannot distinguish an exploiter from a correct
solver. The submissions therefore establish neither that no team exploited
the ordering nor a numerical bound on its scoring advantage. They show that
extraction and calculation errors persisted despite the exposed labels
(Section~\ref{sec:taxonomy}).

\subsection{A truncated first release}

The first release of the hidden inputs truncated embedded documents to a fixed
character budget. xai reports truncated instance documents in both ranked
splits; EDB compares the original and corrected releases, and NTaiwanUs
documents the same issue in Practice. Truncation can remove the target fact or
the facts needed to compute its correction, leaving insufficient evidence for
the requested answer.
% SOURCE: SC03221 Section II-B; SC03222 Section II-B and Table I;
% SC03210 Section V-B. The reports do not all measure the same split.
% NEEDS MACRO: initial content budget (32767 characters), xai's reported
% truncation rates (38 percent Development, 31 percent Test), and NTaiwanUs's
% Practice count (185 of 332). Retain source values; do not estimate new ones.

We rebuilt the hidden inputs from corrected filing content and republished
them before the Test deadline, retaining the case ids and gold answers and
allowing participants to resubmit. This restored content without repairing the
ordering leak. The unchanged gold file is identified by its hash in
Section~\ref{sec:eval}; that hash does not identify which input release a team
used. EDB reports a closed instance document in every corrected case, and the
corrected Development prompts have a median length of
\tthreeMedianDevPromptChars characters. A closed XML document does not by
itself establish that every fact from the original filing is present.
% NEEDS MACRO: original Development median prompt length from SC03222 Table I.
% NEEDS EVIDENCE: input-release hashes and per-submission provenance are needed
% to establish which version each ranked system actually used.

The public Practice set retained its truncated content. Its scores therefore
reflect different evidence availability as well as a different case mix; they
should not be treated as directly comparable with ranked-phase scores. Future
releases should record input versions alongside gold versions and check that
the evidence required by each question survives dataset construction.

\subsection{Multiple accounts under one system}

Two entries were merged into a single ranked row each. In the first, one team
registered two contact addresses 57 seconds apart under the same team name, and
the first and last uploads from each account were byte-identical. In the second,
one system submitted under three addresses and four names, all three uploading
the byte-identical 59,573-byte file; the final upload from the third account
differs only in formatting and is identical to it on all \tthreeNumCases answers.

We merged rather than disqualified. The Test phase returns no score, so extra
identities could not be used to choose between candidate files, and no different
file was in fact produced; with no demonstrated scoring advantage, removal from
the ranking would have been disproportionate. The decision is published with the
results, with every merged row naming each alias it submitted under.

The accounts did, however, increase access to Development feedback. The Development
phase limits submissions per \emph{account} to three per day, and the second
cluster ran six accounts, reaching 9--18 scored Development submissions per day
between 21 and 26 October, against the three per day the rule intended. Since
Development returns a score, that is a real multiplication of feedback against a
hidden set, even though no single account broke its quota and Development does
not enter the final ranking. A per-team rather than per-account quota is
required.

\section{Limitations and lessons for the next edition}
\label{sec:limits}

\textbf{No clean cases.} Every case in all three sets is an inconsistency. The
benchmark measures a system's ability to quantify a discrepancy it is pointed
at, and measures nothing about false positives. A next edition should include
cases where the reported value is already correct, at which point precision and
recall on detection become reportable and the task comes closer to what an
auditor is actually asked to do. Participant reports of multiple valid
candidates also motivate specifying the target dimensional member or allowing
multiple defensible answers, subject to organizer verification
(Section~\ref{sec:systems}).

\textbf{Spread carried by few cases.} \texttt{DQC\_US\_0117} provides 54 of
\tthreeNumCases cases and almost all of the discrimination, while
\texttt{DQC\_US\_0126} provides 464 and almost none. The quota should be set by
the measured discriminating power of each rule, not by its share of the source
collection.

\textbf{Publish the tiebreak before the results.} The ordering used for the
Development leaderboard throughout the Cup was never written into the task
terms. Five pairs of teams, including the leading pair, finished on identical
accuracy, so the undocumented ordering was load-bearing by the time the results
were compiled. As Section~\ref{sec:results} argues, it should be published
from the outset as a listing rule rather than a placing rule.

\textbf{Shuffle before assigning ids, and count the quota per team.} Both
lessons come from Section~\ref{sec:integrity} rather than from any modelling
decision. Any structure correlated with the label, including ordering, file
position and id ranges, is part of the hidden set and must be randomized
before release; and because identity is cheap, a per-day quota must attach to
the team it is about rather than to an account.

\section{Conclusion}

Task~3 evaluates recovery of a reported financial value and computation of its
correction from XBRL evidence. The results separate failures that aggregate
accuracy conceals: extraction mismatches persist even when the correction
operation is correct, while the dimensional cross-check carries the spread
across teams (Section~\ref{sec:analysis}). The Working Notes add an architectural
observation: most documented systems execute rules without a language model at
prediction time. This characterizes the submitted systems, not the relative
capabilities of rule engines and language models.

The next edition should include clean cases, expand discriminating rule
coverage, and compare Development and Test outputs from matched pipelines.
Explicit targets, versioned inputs, shuffled identifiers and published
joint-placing rules would make the evaluation easier to interpret and audit.
Together, these changes would test whether systems can both verify financial
evidence and recognize when no correction is needed.

\section*{Acknowledgements}

We thank Elias T.-H. Shieh (University of Illinois Urbana-Champaign; team
NTaiwanUs) for privately reporting the case-id ordering defect described in
Section~\ref{sec:integrity} rather than exploiting it.

We thank all \tthreeNumTeams participating teams for their submissions and their
Working Notes.

\bibliographystyle{IEEEtran}
\bibliography{refs}

\end{document}

%% file: tables/numbers.tex
\newcommand{\tthreeNumTeams}{23\xspace}
\newcommand{\tthreeNumSubs}{79\xspace}
\newcommand{\tthreeNumScored}{23\xspace}
\newcommand{\tthreeNumLate}{0\xspace}
\newcommand{\tthreeNumCases}{680\xspace}
\newcommand{\tthreeJointGroups}{5\xspace}
\newcommand{\tthreeTopTeams}{Polymanes and FinVeritas\xspace}
\newcommand{\tthreeTopAcc}{97.79\xspace}
\newcommand{\tthreeTopCorrect}{665\xspace}
\newcommand{\tthreeAccMedian}{95.88\xspace}
\newcommand{\tthreeAccMin}{71.62\xspace}
\newcommand{\tthreeRuleMinAcc}{5.56\xspace}
\newcommand{\tthreeRuleMaxAcc}{98.15\xspace}

\newcommand{\tthreeGapMin}{8.02\xspace}
\newcommand{\tthreeGapMax}{48.51\xspace}
\newcommand{\tthreeTeamsAboveNinetyFive}{16\xspace}
\newcommand{\tthreeMeanSER}{0.24\xspace}
\newcommand{\tthreeMeanEER}{1.84\xspace}
\newcommand{\tthreeMeanCER}{3.90\xspace}
\newcommand{\tthreeGoldHash}{bd036288f315ed43\xspace}
\newcommand{\tthreeMedianPromptChars}{96,912\xspace}
\newcommand{\tthreeMedianDevPromptChars}{112,066\xspace}
\newcommand{\tthreeMaxPromptChars}{765,256\xspace}
\newcommand{\tthreeDeadlineAoE}{2026-10-25 23:59 AoE\xspace}
\newcommand{\tthreeWorkingNotesDeadline}{2 November 2026, 23:59 AoE\xspace}
\newcommand{\tthreeDevComparable}{18\xspace}
\newcommand{\tthreeDevExcluded}{5\xspace}
\newcommand{\tthreeDevDropMin}{0.29\xspace}
\newcommand{\tthreeDevDropMedian}{2.35\xspace}
\newcommand{\tthreeDevDropMax}{6.03\xspace}
\newcommand{\tthreeDevImproved}{0\xspace}
\newcommand{\tthreeDevPerfectTeams}{sader and xai\xspace}
\newcommand{\tthreeDevPerfectTest}{93.97 and 97.50\xspace}
\newcommand{\tthreeDevTotalSubs}{348\xspace}
\newcommand{\tthreeDevCorr}{+0.26\xspace}
\newcommand{\tthreeDevCorrTrimmed}{+0.49\xspace}
\newcommand{\tthreeScorerDeltaMin}{0.00\xspace}
\newcommand{\tthreeScorerDeltaMedian}{0.15\xspace}
\newcommand{\tthreeScorerDeltaMax}{0.59\xspace}
\newcommand{\tthreeScorerBelow}{0\xspace}
\newcommand{\tthreeScorerIdentical}{3\xspace}
\newcommand{\tthreeScorerMoved}{9\xspace}
\newcommand{\tthreeScorerTiePairs}{5\xspace}
\newcommand{\tthreeScorerTieFlipped}{4\xspace}
\newcommand{\tthreeLeadDetAcc}{97.65\xspace}
\newcommand{\tthreeLeadDetCer}{0.00\xspace}
\newcommand{\tthreeLeadDetEer}{2.35\xspace}
\newcommand{\tthreeErrJudgements}{15,640\xspace}
\newcommand{\tthreeErrAccuratePct}{93.81\xspace}
\newcommand{\tthreeErrExtWrong}{574\xspace}
\newcommand{\tthreeErrExtScale}{0\xspace}
\newcommand{\tthreeErrExtSign}{0\xspace}
\newcommand{\tthreeErrExtZeroPct}{11.85\xspace}
\newcommand{\tthreeErrExtWithinTwo}{114\xspace}
\newcommand{\tthreeErrExtOnTwentySix}{0\xspace}
\newcommand{\tthreeErrExtOnFifteen}{480\xspace}
\newcommand{\tthreeErrCalWrong}{394\xspace}
\newcommand{\tthreeErrCalNoError}{168\xspace}
\newcommand{\tthreeErrCalNoErrorPct}{42.64\xspace}
\newcommand{\tthreeErrCalNoErrorTeams}{7\xspace}
\newcommand{\tthreeErrCalNoErrorTopTwo}{143\xspace}
\newcommand{\tthreeSigComplete}{23\xspace}
\newcommand{\tthreeSigFullNegation}{13\xspace}
\newcommand{\tthreeSigFullNegAccMin}{87.65\xspace}
\newcommand{\tthreeSigFullNegAccMax}{91.98\xspace}
\newcommand{\tthreeSigOffRuleTeams}{7\xspace}
\newcommand{\tthreeSigOffRuleMax}{33.33\xspace}
\newcommand{\tthreeSigOffRuleMaxCases}{18\xspace}
\newcommand{\tthreeSigGoldNegTwentySix}{10.78\xspace}
\newcommand{\tthreeSigNegTwentySixMin}{10.34\xspace}
\newcommand{\tthreeSigNegTwentySixMax}{12.72\xspace}
\newcommand{\tthreeSigIdentMax}{18.38\xspace}
\newcommand{\tthreeSigIdentZero}{16\xspace}
\newcommand{\tthreeSysNoModel}{16\xspace}

\newcommand{\tthreeSysModelRank}{22\xspace}

\newcommand{\tthreeSysReported}{17\xspace}
\newcommand{\tthreeSysPending}{6\xspace}
\newcommand{\tthreeSysTopRank}{1\xspace}
\newcommand{\tthreeSysWorstRank}{22\xspace}
\newcommand{\tthreeRuleTwentySixMedian}{100.00\xspace}
\newcommand{\tthreeRuleTwentySixMean}{98.97\xspace}
\newcommand{\tthreeMaxSER}{1.32\xspace}
\newcommand{\tthreeBlockSERMax}{4.32\xspace}
\newcommand{\tthreeBlockSERZero}{19\xspace}

\newcommand{\tthreeBlockEERRange}{0.62--29.63\xspace}
\newcommand{\tthreeBlockCERRange}{1.85--26.54\xspace}
\newcommand{\tthreeBaselineRuleAcc}{33.09\xspace}
\newcommand{\tthreeBaselineSignDevAcc}{19.85\xspace}
\newcommand{\tthreeBaselineRuleDevDet}{31.76\xspace}

%% file: tables/dataset.tex
% Generated by tools/make_tables.py -- do not edit by hand.
\begin{table}[t]
\caption{The three Task~3 sets. Practice is the public FinMR sample shipped with the starter kit; Development and Test are organizer-built, disjoint at the level of the filing company, and were never released with their labels. Prompt length is the whole case as the participant receives it: the question plus the schema, the five linkbases, the instance document and the US GAAP taxonomy.}
\label{tab:data}
\centering
\footnotesize
\setlength{\tabcolsep}{5pt}
\begin{tabular}{@{}l r r r@{}}
\toprule
\rowcolor{TableHeader}
 & Practice & Dev. & Test \\
\midrule
\rowcolor{TableStripe}
Cases & 332 & 680 & 680 \\
\quad \texttt{0015} & 110 & 162 & 162 \\
\rowcolor{TableStripe}
\quad \texttt{0117} & 120 & 54 & 54 \\
\quad \texttt{0126} & 102 & 464 & 464 \\
\addlinespace
\rowcolor{TableStripe}
Filing companies & --- & 228 & 227 \\
\addlinespace
Prompt chars, median & 112,008 & 112,066 & 96,912 \\
\rowcolor{TableStripe}
Prompt chars, max & 162,065 & 827,822 & 765,256 \\
\addlinespace
Cases with reported value & & & \\
\rowcolor{TableStripe}
\quad already correct & 0 & 0 & 0 \\
\bottomrule
\end{tabular}
\end{table}

%% file: tables/results.tex
% Generated by tools/make_tables.py -- do not edit by hand.
\begin{table*}[t]
\caption{Final Task~3 Test results. All 23 ranked teams, each scored on its last
valid submission before the deadline, over all 680 held-out cases.
Teams on an identical ACC are joint at that rank and share a rank number; the order printed inside such a group follows the tiebreak (ACC, then CER, EER, SER, then team name), which decides the listing and not the placing. ACC is the share of cases graded Accurate; SER, EER and CER are the structural, extraction and calculation error rates. The rubric short-circuits, so the four sum to 100.}
\label{tab:results}
\centering
\footnotesize
\setlength{\tabcolsep}{4.5pt}
\begin{tabular}{@{}r l rrrr rrr r rr@{}}
\toprule
\rowcolor{TableHeader}
 & & \multicolumn{4}{c}{All 680 cases} & \multicolumn{3}{c}{ACC per DQC rule} & & \multicolumn{2}{c}{Development} \\
\cmidrule(lr){3-6}\cmidrule(lr){7-9}\cmidrule(l){11-12}
\rowcolor{TableHeader}
Rank & Team & ACC & SER & EER & CER & \texttt{0015} & \texttt{0117} & \texttt{0126} & Subs. & Best & $\Delta$ \\
\midrule
\rowcolor{TableHighlight}
=1 & Polymanes$^{\dagger}$ & \textbf{97.79} & 0.00 & 0.44 & 1.76 & 91.36 & 98.15 & 100.00 & 6 & 98.09 & $-$0.30 \\
\rowcolor{TableHighlight}
=1 & FinVeritas & \textbf{97.79} & 0.00 & 0.29 & 1.91 & 91.36 & 98.15 & 100.00 & 5 & ---$^{\ddagger}$ & --- \\
\rowcolor{TableStripe}
3 & xai & 97.50 & 0.00 & 0.59 & 1.91 & 90.12 & 98.15 & 100.00 & 1 & 100.00 & $-$2.50 \\
4 & FinProbeBench & 97.21 & 0.00 & 1.03 & 1.76 & 91.98 & 88.89 & 100.00 & 5 & 97.94 & $-$0.73 \\
\rowcolor{TableStripe}
5 & Patodiya Research & 96.62 & 0.15 & 0.59 & 2.65 & 90.74 & 85.19 & 100.00 & 1 & 97.06 & $-$0.44 \\
=6 & EDB & 96.47 & 0.00 & 1.47 & 2.06 & 89.51 & 87.04 & 100.00 & 8 & 98.82 & $-$2.35 \\
\rowcolor{TableStripe}
=6 & TieOut & 96.47 & 0.29 & 0.74 & 2.50 & 91.36 & 81.48 & 100.00 & 4 & 98.09 & $-$1.62 \\
=8 & DOVE$^{\dagger}$ & 96.32 & 0.00 & 1.03 & 2.65 & 91.36 & 79.63 & 100.00 & 4 & 99.70 & $-$3.38 \\
\rowcolor{TableStripe}
=8 & NIA.XS & 96.32 & 0.15 & 0.74 & 2.79 & 90.12 & 83.33 & 100.00 & 3 & 96.91 & $-$0.59 \\
10 & abbo & 96.18 & 0.15 & 2.35 & 1.32 & 88.89 & 85.19 & 100.00 & 3 & ---$^{\ddagger}$ & --- \\
\rowcolor{TableStripe}
11 & HumanSlop & 96.03 & 0.00 & 1.91 & 2.06 & 87.65 & 87.04 & 100.00 & 3 & 98.38 & $-$2.35 \\
12 & lucaluo925 & 95.88 & 0.15 & 2.50 & 1.47 & 88.27 & 83.33 & 100.00 & 10 & 98.38 & $-$2.50 \\
\rowcolor{TableStripe}
13 & NTaiwanUs & 95.59 & 0.15 & 1.76 & 2.50 & 86.42 & 85.19 & 100.00 & 2 & 98.24 & $-$2.65 \\
14 & bluck & 95.44 & 0.44 & 1.03 & 3.09 & 90.74 & 77.78 & 99.14 & 1 & ---$^{\ddagger}$ & --- \\
\rowcolor{TableStripe}
=15 & Terng & 95.29 & 0.15 & 1.18 & 3.38 & 91.98 & 64.81 & 100.00 & 4 & 97.79 & $-$2.50 \\
=15 & besk.tech & 95.29 & 0.15 & 1.03 & 3.53 & 88.89 & 83.33 & 98.92 & 3 & 96.75 & $-$1.46 \\
\rowcolor{TableStripe}
17 & zhuozhuowang & 94.71 & 0.29 & 2.65 & 2.35 & 90.12 & 64.81 & 99.78 & 1 & 97.06 & $-$2.35 \\
18 & Ledger Logic & 94.26 & 0.15 & 0.74 & 4.85 & 90.74 & 55.56 & 100.00 & 3 & ---$^{\ddagger}$ & --- \\
\rowcolor{TableStripe}
=19 & KevinSoLab & 93.97 & 0.59 & 2.06 & 3.38 & 88.27 & 59.26 & 100.00 & 1 & 97.19 & $-$3.22 \\
=19 & sader & 93.97 & 0.00 & 1.91 & 4.12 & 88.89 & 57.41 & 100.00 & 7 & 100.00 & $-$6.03 \\
\rowcolor{TableStripe}
21 & Tick \& Tie & 92.65 & 0.59 & 2.21 & 4.56 & 83.33 & 68.52 & 98.71 & 2 & 92.94 & $-$0.29 \\
22 & Ting-Yi & 79.12 & 0.74 & 7.35 & 12.79 & 56.79 & 53.70 & 89.87 & 1 & ---$^{\ddagger}$ & --- \\
\rowcolor{TableStripe}
23 & baekyounghan & 71.62 & 1.32 & 6.76 & 20.29 & 41.36 & 5.56 & 89.87 & 1 & 77.49 & $-$5.87 \\
\bottomrule
\end{tabular}

\vspace{4pt}
\begin{minipage}{\textwidth}
\footnotesize
$^{\dagger}$\,One system that submitted from more than one account, ranked once (Section~\ref{sec:integrity}).
$^{\ddagger}$\,Development figure not on the same scoring basis as the Test score, so no comparison is drawn (Section~\ref{sec:devtest}).
\textit{Best} is the highest ACC the team reached on the Development set, over all its development submissions; $\Delta$ is Test minus that.
Scored by \texttt{openai/gpt-5-mini}, prompt \texttt{finmr-judge-v1}, evaluation version \texttt{1.1}.
\end{minipage}
\end{table*}

%% file: tables/signatures.tex
\begin{table}[t]
\caption{What the submitted numbers say about each system, independent of the Working Notes. Neg.\ is the share of a rule's cases answered with $\mathit{calculated}=-\mathit{extracted}$, the operation \texttt{DQC\_US\_0015} calls for; Ident.\ is the share of all \tthreeNumCases cases answered with $\mathit{calculated}=\mathit{extracted}$. Teams in final rank order; the gold row is the baseline.}
\label{tab:signatures}
\centering
\footnotesize
\setlength{\tabcolsep}{6pt}
\begin{tabular}{@{}lrrrr@{}}
\toprule
\rowcolor{TableHeader}
& \multicolumn{2}{c}{\texttt{0015}} & \texttt{0117} & All \\
\cmidrule(lr){2-3}\cmidrule(lr){4-4}\cmidrule(l){5-5}
\rowcolor{TableHeader}
Team & Neg. & ACC & Neg. & Ident. \\
\midrule
\rowcolor{TableHighlight}
\textit{gold} & 100.00 & 100.00 & 0.00 & 0.00 \\
\midrule
Polymanes & 100.00 & 91.36 & 0.00 & 0.00 \\
\rowcolor{TableStripe}
FinVeritas & 100.00 & 91.36 & 0.00 & 0.00 \\
xai & 100.00 & 90.12 & 0.00 & 0.00 \\
\rowcolor{TableStripe}
FinProbeBench & 100.00 & 91.98 & 0.00 & 0.00 \\
Patodiya Research & 99.38 & 90.74 & 1.85 & 0.00 \\
\rowcolor{TableStripe}
EDB & 100.00 & 89.51 & 1.85 & 0.00 \\
TieOut & 100.00 & 91.36 & 0.00 & 0.00 \\
\rowcolor{TableStripe}
DOVE & 100.00 & 91.36 & 0.00 & 0.15 \\
NIA.XS & 98.77 & 90.12 & 1.85 & 0.00 \\
\rowcolor{TableStripe}
abbo & 100.00 & 88.89 & 0.00 & 0.00 \\
HumanSlop & 100.00 & 87.65 & 1.85 & 0.00 \\
\rowcolor{TableStripe}
lucaluo925 & 100.00 & 88.27 & 1.85 & 0.00 \\
NTaiwanUs & 98.77 & 86.42 & 1.85 & 0.00 \\
\rowcolor{TableStripe}
bluck & 99.38 & 90.74 & 14.81 & 0.44 \\
Terng & 100.00 & 91.98 & 0.00 & 0.00 \\
\rowcolor{TableStripe}
besk.tech & 100.00 & 88.89 & 3.70 & 0.00 \\
zhuozhuowang & 99.38 & 90.12 & 33.33 & 0.00 \\
\rowcolor{TableStripe}
Ledger Logic & 100.00 & 90.74 & 3.70 & 0.29 \\
KevinSoLab & 88.89 & 88.27 & 18.52 & 0.00 \\
\rowcolor{TableStripe}
sader & 99.38 & 88.89 & 0.00 & 1.76 \\
Tick \& Tie & 86.42 & 83.33 & 1.85 & 1.32 \\
\rowcolor{TableStripe}
Ting-Yi & 59.88 & 56.79 & 3.70 & 10.29 \\
baekyounghan & 43.21 & 41.36 & 9.26 & 18.38 \\
\bottomrule
\end{tabular}
\end{table}

%% file: tables/systems.tex
\begin{table*}[t]
\caption{The \tthreeSysReported systems whose teams submitted Working Notes, in final rank order. ``LM'' is whether a language model produces any part of the answer at prediction time; several of the teams below used models to write their code, which is a different thing and not what this column records.}
\label{tab:systems}
\centering
\footnotesize
\setlength{\tabcolsep}{5pt}
\begin{tabular}{@{}l l c r >{\raggedright\arraybackslash}p{0.68\textwidth}@{}}
\toprule
\rowcolor{TableHeader}
Team & Notes & LM & Rank & Rule implementation \\
\midrule
\rowcolor{TableStripe}
FinVeritas & \cite{wnsc03217} & no & 1 & own rule implementation, written against Arelle and its XULE processor \\
Polymanes & \cite{wnsc03218} & no & 1 & own implementation of the three rules over a parser for the embedded documents \\
\rowcolor{TableStripe}
xai & \cite{wnsc03221} & no & 3 & the three rules re-implemented line by line from the published XULE source \\
FinProbeBench & \cite{wnsc03229} & no & 4 & own implementation from the rule source; the policy for ambiguous cases chosen on Development \\
\rowcolor{TableStripe}
Patodiya Research & \cite{wnsc03215} & no & 5 & rule execution as a reference system, no model calls at prediction time \\
EDB & \cite{wnsc03222} & no & 6 & deterministic program following XULE semantics: duplicate facts, unit alignment, rounding tolerance \\
\rowcolor{TableStripe}
TieOut & \cite{wnsc03226} & no & 6 & concepts resolved by namespace, facts aligned by context and unit, role-specific calculation graphs rebuilt, with separate sign, dimension and summation checks \\
DOVE & \cite{wnsc03230} & no & 8 & difference-oriented verification and execution over parsed relations, deterministic \\
\rowcolor{TableStripe}
NIA.XS & \cite{wnsc03214} & no & 8 & template-level program synthesis for Task 1; rule execution for Task 3 \\
abbo & \cite{wnsc03227} & no & 10 & rule-based solver, cross-checked against the official data quality engine \\
\rowcolor{TableStripe}
HumanSlop & \cite{wnsc03232} & no & 11 & the three rules re-implemented from the official XULE source, routed by rule scope \\
lucaluo925 & \cite{wnsc03201} & no & 12 & own rule engine, built from the published XULE source \\
\rowcolor{TableStripe}
NTaiwanUs & \cite{wnsc03210} & no & 13 & lxml parser and own implementation of the three rules from public specifications \\
besk.tech & \cite{wnsc03212} & no & 15 & custom parser and rule implementation with candidate selection \\
\rowcolor{TableStripe}
KevinSoLab & \cite{wnsc03211} & no & 19 & multi-pass calculation-linkbase auditing with exact rational arithmetic \\
sader & \cite{wnsc03219} & no & 19 & own candidate construction and sign rules; does not implement the full applicability logic \\
\rowcolor{TableStripe}
Ting-Yi & \cite{wnsc03216} & \textbf{yes} & 22 & a GPT-6-class model with evidence-gated repair \\
\bottomrule
\end{tabular}
\end{table*}

%% file: tables/systems-coverage.tex
% Generated by tools/make_tables.py from data/systems.json.
Working Notes were due \tthreeWorkingNotesDeadline. \tthreeSysReported of the \tthreeNumTeams ranked teams submitted a paper describing their system, covering ranks \tthreeSysTopRank--\tthreeSysWorstRank of the final standings; the other \tthreeSysPending are known to us only through their submissions, measured in Section~\ref{sec:signatures}. This subsection therefore describes the systems whose authors documented them, and is not a survey of the field.